# *The contribution of open publishing infrastructures to the scholarly record: Open Journal Systems as a case study*

Carolina Pradier[1], Diego Chavarro[2], Diego Kozlowski[1], Vincent Larivière[1,3,4,5] & Juan Pablo Alperin[2,6]*

1. Chaire UNESCO sur la science ouverte, École de bibliothéconomie et des sciences de l’information, Université de Montréal, Montréal, Québec, Canada.
2. Public Knowledge Project, Simon Fraser University, British Columbia, Canada.
3. Consortium Érudit, Montréal, Québec, Canada.
4. Department of Science and Innovation, National Research Foundation Centre of Excellence in Scientometrics and Science, Technology and Innovation Policy, Stellenbosch University, Stellenbosch, South Africa.
5. Observatoire des sciences et des technologies, Centre interuniversitaire de recherche sur la science et la technologie, Université du Québec à Montréal, Montréal, Québec, Canada.
6. School of Interactive Arts and Technology, Simon Fraser University, British Columbia, Canada.

**Corresponding Author*

**ORCID**: 0009-0007-5058-6352; 0000-0001-9116-0891; 0000-0002-5396-3471; 0000-0002-2733-0689; 0000-0002-9344-7439

**Email**: carolina.pradier@umontreal.ca; diego_chavarro@sfu.ca; diego.kozlowski@umontreal.ca; vincent.lariviere@umontreal.ca; juan@alperin.ca

## Abstract

The current scholarly publishing landscape privileges research from institutions in the United States and Europe, which largely define what research questions, methods, objects, and dissemination languages are legitimate. Based on articles published in journals that use Open Journal Systems (OJS) (n = 53,589 journals), we analyze how open publishing infrastructures contribute to democratizing participation in scholarly publishing and to broadening the range of scientific topics represented in the literature. To this end, we compare topics covered by journals using OJS with those represented in a large-scale bibliometric database, OpenAlex, and identify the themes, disciplines, languages, and geographical origins of the research communities that benefit from the platform. Our findings show that OJS supports the dissemination of scientific outputs in languages other than English, and from research communities in Latin America, parts of Africa, and Southeast Asia. These journals broaden and complement the mainstream scholarly record: they contribute to topics that are already well established within the Global North, but also provide publication venues for new research agendas.

**Keywords**: open access, scholarly communication, Global South, science of science, bibliometrics

# Introduction

The advent of digital publishing had the potential of democratizing the circulation of scientific knowledge (Willinsky, 2006). By reducing the costs of scientific publishing, digital technologies lowered barriers to entry and contributed to the creation of new journals, particularly in regions that have historically been underrepresented in scholarly communication (Chavarro et al., 2025; Khanna et al., 2022). This democratizing potential, however, stands in contrast to the current configuration of the scholarly publishing landscape, which was shaped by the parallel processes of commodification and market concentration during the final decades of the twentieth century (Collyer, 2018; Larivière et al., 2015; van Bellen et al., 2025).

As governments and universities reduced their support for scholarly publishing, commercial publishers increasingly displaced academics and professional societies, consolidating a for-profit model. The increasing market share of a small number of multinational publishers since the 1990s contributed to the standardization of publishing practices on a global scale, consolidating the Global North’s control over scholarly publishing and the definition of standards of research excellence (Beigel et al., 2025). This trend was partially offset, however, by the growth of knowledge diffusion circuits in peripheral contexts (Beigel, 2014). Recent studies using large-scale data sources show that academic circuits independent from the US and Europe are gaining strength, as illustrated by the increase in citation and collaboration flows within and between other regions of the world (Xie-Gupta, 2026), and the increasing share of publications written in languages other than English (Pradier, Céspedes, & Larivière, 2026).

However, certain scholarly communities remain subordinated to others. Scholars in peripheral countries were historically relegated to the role of data collection, while scholars in central countries oversaw its analysis and the elaboration of theories (S. H. Alatas, 2000). Despite the growth of China, the dominance of scientific communities from the US and Europe shapes the contents of science in subtler ways, by defining the legitimate questions, methods, and objects of study (Akena, 2012; Collyer, 2018), as well as the dominant language of scholarly communication (S. F. Alatas, 2022).

Societies in central countries are treated as canonical objects of study, often attracting disproportionate attention and resources, while implicitly serving as “a stand-in for the analysis of societies and institutions in general” (Krause, 2016, p. 200). This generates a cumulative advantage: studies of canonical cases are more readily interpreted, compared with existing findings, and incorporated into broader theoretical debates, whereas research focusing on other contexts often requires extensive contextualization and justification of its empirical and theoretical relevance. Even when non-canonical cases are examined, theoretical frameworks derived from canonical contexts may fit poorly with the realities under study, limiting opportunities for meaningful scientific contributions (Fishberg et al., 2024).

Taken together, the hierarchization of both the subjects and objects of scientific enquiry reinforces the “implicit belief that knowledge produced by authors in the global North about societies and individuals in the global North is more generalizable than knowledge produced by, in, and about peoples in the global South” (Castro Torres & Alburez-Gutierrez, 2022, p. 5). The location and legitimacy of knowledge have therefore become deeply intertwined (Kubota, 2020). Such dominance of the Global North is crystallized in the widespread use of journals indexed in the Web of Science and Scopus as standards of academic excellence across evaluation systems (Beigel, 2025),[1] despite these sources underrepresenting science produced in the Global South (Asubiaro et al., 2024; Mongeon & Paul-Hus, 2016).

Recent research has shown that a significant and growing body of scholarship exists beyond what is published by the largest publishers (Kulczycki et al., 2026; van Bellen et al., 2025), in part supported by the open-source publishing platform Open Journal Systems (OJS) developed by the Public Knowledge Project (PKP). This software was “designed to reduce the clerical, management, and publishing costs of journals” (Willinsky, 2006, p. 74) to encourage the development of open access publications. Compared with journals indexed in major bibliometric databases, journals using OJS (JUOJS) are more likely to be published in the Global South, in languages other than English, and in the social sciences (Khanna et al., 2022). By enabling scientific communities to publish journals independently of commercial infrastructures, OJS contributes to challenging established hierarchies in the circulation of scientific knowledge. However, these journals have historically struggled to attain the same visibility and legitimacy as those published, generally commercially, in the Global North.

OJS primarily hosts journals managed by academic institutions (Chtena et al., 2026; Edgar & Willinsky, 2010), which “commonly operate with limited resources, on a non-profit basis, and with the mission to support disciplinary communities, foster regionally grounded scholarship, and democratize knowledge production—particularly in underrepresented linguistic, geographic, or disciplinary contexts” (Nazarovets et al., 2026, p. 704). Although these scholar-led journals play a crucial role in supporting scholarship in contexts neglected by commercial publishers, they frequently operate on minimal financial resources and mostly rely on volunteer work (Alperin et al., 2026; Bosman et al., 2021). The rapid growth in the number of non-commercial journals since the 2000s, however, suggests that infrastructures such as OJS have reduced the financial and administrative burden associated with operating these publication venues (Nazarovets et al., 2026).

[1] See, for instance, research evaluation criteria in Latin America (Beigel, 2022; Salatino & López Ruiz, 2021), Eastern Europe (Hladchenko, 2022; Kosyakov & Guskov, 2022), China (Shu et al., 2022), Indonesia (Fry et al., 2023), and South Africa (Tomaselli, 2018), among others.

While previous research has documented which scholarly communities rely on non-commercial publishing infrastructures and how these infrastructures support research outside the commercial publishing circuit, much less is known about their impact on the content of scientific knowledge (Alperin et al., 2026; Bosman et al., 2021; Kulczycki et al., 2026). In this study, we examine whether the OJS infrastructure contributes to expanding the range of scientific topics represented in the scholarly literature. Chavarro, Tang, and Ràfols (2017) conceptualized this expansion as knowledge gap-filling: the production of knowledge that falls outside the focus of mainstream journals while remaining relevant to science as a global commons. Previous efforts to operationalize this concept did not examine the topics discussed by journals directly, but instead relied on citation patterns, defining gap-filling journals as those that serve local audiences while building upon local knowledge sources (Di Césare et al., 2026).

We provide a global, large-scale examination of the scientific topics covered by journals, comparing the research published in JUOJS with that indexed in the OpenAlex database. As more inclusive indexing improves the coverage of research that is locally oriented and disseminated in languages other than English (Chavarro et al., 2025; Meyer, 2026; Pradier, Kozlowski, et al., 2026), there is an opportunity to better understand how publications relying on non-commercial publishing infrastructures such as OJS contribute to global scholarship. Conversely, this paper examines whether, in addition to reinforcing inequalities in the scientific field, the commercial oligopoly of academic publishers narrows the scope of scientific knowledge. Thus, we go beyond identifying the disciplines, languages, and geographic origins of the voices that JUOJS amplify, asking whose knowledge and what knowledge is being added to the scholarly record.

## Data and Methods

### *Data*

Data for this article were retrieved from PKP and OpenAlex (Priem et al., 2022). We use OpenAlex as the benchmark bibliometric database because of its broad coverage. Compared to exclusive bibliometric databases, OpenAlex provides a better representation of publications from the Global South (Khanna et al., 2022; Maddi et al., 2025; Maricato et al., 2023) and greater linguistic diversity (Céspedes et al., 2025). Despite this, regions with limited resources for scholarly publishing still struggle for visibility, as inclusion in OpenAlex, until earlier this year, showed a strong dependence on having DOIs assigned to publications (Chavarro et al., 2025; Meyer, 2026). Today, 95% of JUOJS have articles indexed in OpenAlex (Meyer, 2026). Our analysis, conducted before this latest inclusion, overcame this limitation by combining a sample from the OpenAlex corpus excluding JUOJS and a corpus of JUOJS from PKP.

OpenAlex publications were retrieved from a snapshot made in January 2026. This snapshot was made available as part of the MultiObs project at Universidade Estadual de Campinas in Brazil. Previous research has pointed out several limitations in terms of the quality of OpenAlex’s metadata (Alperin et al., 2024; Culbert et al., 2025). Consequently, we limit our analysis to journal articles with a title and abstract published between 2000 and 2024 that report at least one reference.

The OJS corpus is a database of bibliographic records for journals using OJS that were compiled in February 2026. These journals expose their bibliographic records through an API endpoint. Given the large diversity of journals, we kept only those with an ISSN in ISSN.org and at least 5 publications per year on average between 2000 and 2024. Our data includes 53,589 journals using OJS. Our corpus contains a heterogeneous set of journals, with a median of 111 and a maximum of 35,795 documents per journal over the whole period.

Field and domain information was retrieved from the OpenAlex database. For OJS articles that were not indexed in OpenAlex, if other publications sharing the same ISSN were indexed, the most frequent field (domain) assigned to their ISSN was assigned to that publication. Otherwise, the publication’s field (domain) was labeled Unknown. Language and journal country information were retrieved from OJS and OpenAlex’s metadata respectively. Importantly, our geographic analysis focuses on the country where journals are based rather than the authors’ institutional affiliation, as this information is not available for OJS articles. However, a journal's geographical location does not necessarily indicate that its content is focused on that specific context. In particular, this is the case for the “Mainstream journals, often owned by large academic publishing companies in the United Kingdom, the Netherlands, or the United States” (Di Césare & Robinson-Garcia, 2026b, p. 5).

### *Methods*

We inferred the topics of the publications by applying the model by Grootendorst (2022) along with LaBSE (Language-agnostic BERT sentence embedding model) (Feng et al., 2022), using articles’ titles and abstracts to train a multilingual semi-supervised BERTopic. Given the multilingual nature of our corpus, we used the LaBSE embedding to ensure that articles addressing the same topic in different languages were at the shortest possible distance in the semantic space. We chose this embedding model because it prioritizes content over language when defining the position of each document in the semantic space. Given our computational limitations, our model was trained on our complete OJS corpus (*n = 14,131,925 papers*), and a random sample of OpenAlex (*n = 17,357,675 papers*)[2]. Given the size of our corpus, our workflow required partitioning the data into smaller subsets for processing. Each 1-million-document partition contained OJS and OpenAlex publications in the same proportions as the full corpus. The documents in each partition were embedded and used to train a separate topic model, after which all sub-models were merged into a single final topic model.

Consider three partitions of the corpus, *a*, *b*, and *c*. The merging process implemented by BERTopic[3] acts sequentially, starting with model *a*, evaluating the semantic similarity between the topics in model *a* and model *b*. Similar topics are merged into the same topic, and new dissimilar topics provided by model *b* are included as new topics in model *ab*. The algorithm then evaluates the semantic similarity of topics in model *ab* and model *c*, and new dissimilar topics provided by model *c* are included as new topics in model *abc*. The process is completed when all partitions have been evaluated.

If partitions had been generated randomly, some disciplines would have had a very weak presence in each partition, rendering almost impossible the identification of distinct topics within small disciplines. On the other hand, keeping each partition restricted to a single discipline would have been detrimental to the identification of multidisciplinary topics. In order to ensure an adequate representation of both the topics addressed by the smallest disciplines and interdisciplinary topics, the partitions for the first 4 million documents were built using a stratified sample by discipline, and the corpus that produced all remaining partitions was ordered by discipline (see Figure S1 for a detailed report of the topic contribution of each sub-model to the final model). Finally, the topic model clustered together the documents either incorrectly indexed as articles or containing incomplete or poor-quality metadata[4] based on their titles and abstracts. These topics (and the documents included within them) were manually excluded from the content analysis.

Our final topic model includes 2,544 topics, with sizes ranging between 109 and 768,547 documents. We considered 100 publications as the minimum topic size for each sub-model, based on the level of detail we considered useful for understanding our corpus. We favored this approach rather than focusing on larger clusters of documents in order to provide a detailed portrait of our corpus. Consequently, individual topics are not as informative as broader regions of the topic space described by our model. Although we mention individual topics as examples in the results section, they should be interpreted with this limitation in mind.

---

[2] We initially extracted a random sample of 20 million publications from OpenAlex to create the comparison corpus, a size chosen to provide a sufficiently large and representative sample of the OpenAlex literature. After applying quality control procedures to remove records with incomplete or unsuitable textual information (primarily publications lacking abstracts), the final OpenAlex training sample comprised 17,357,675 publications.

[3] As described in the BERTopic documentation: https://maartengr.github.io/BERTopic/getting_started/merge/merge.html#min_similarity

[4] For example, the document with the following abstract: “Click on the PDF for an Executive Summary and the full report. Visit the HDRU website for a complete listing of HDRU publications at: http://hdru.dnr.cornell.edu/”.

Topic labels were automatically assigned using the language model *gpt-6.2-sol* (Kozlowski et al., 2026). The representations of the topic space presented in the results section were created by applying dimensionality reduction techniques to the topics’ embeddings—computed as the average position of each topic’s documents in the semantic space. Specifically, we followed the standard procedure of applying PCA—reducing the topic space from 768 to 200 dimensions—followed by t-SNE (Kobak & Linderman, 2021; Wani, 2025)—to arrive at 2 dimensions. We assigned each topic to the research domain associated with most of its articles. In cases where no single domain had a clear dominance, the topic was considered multidisciplinary.

Given the magnitude of the corpus and the level of detail of the topic modeling, it is out of scope for this project to provide a topic-level analysis of the results. For this reason, we provide an interactive website for readers to further explore our results.[5] The following section describes the topic space, including the distribution of topics across disciplines and languages, as well as the proportion of articles within each topic published in a JUOJS or a journal based in the Global North (Europe, North America, Australia, or New Zealand).

## Results

The number of JUOJS increased steadily over time, reaching a peak of 47,131 journals with at least one publication in 2023 (Figure 1A). The average annual output per journal has increased consistently throughout the study period, although the median has remained stable, fluctuating between 15 and 20 articles per year (Figure 1B). Journal output is homogeneous across research domains, with median articles per journal ranging between 117 for the physical sciences and 137 for the life sciences (Figure 1C). JUOJS are based most frequently in Indonesia[6], followed by Brazil and, to a lesser extent, India, Spain, the United States, Ukraine, Thailand, Colombia, Pakistan, and Argentina (Figure 1D). However, journal size differs markedly across countries. Indonesian journals typically publish relatively few articles, whereas journals in countries such as Brazil, Ukraine, and Spain tend to have higher output (Figure 1E). Consequently, although Indonesia accounts for 44.3% of the journals in our corpus (Figure 1D), 22.7% of the articles in a JUOJS are published in an Indonesian journal (Figure S2).

[5] https://vlab.ebsi.umontreal.ca/ojs_app/

[6] These results are in line with previous studies reporting the recent expansion of Indonesian scientific output and the widespread adoption of open access practices in Indonesia following the research evaluation policies introduced between 2014 and 2017 (Fry et al., 2023; Van Noorden, 2019).

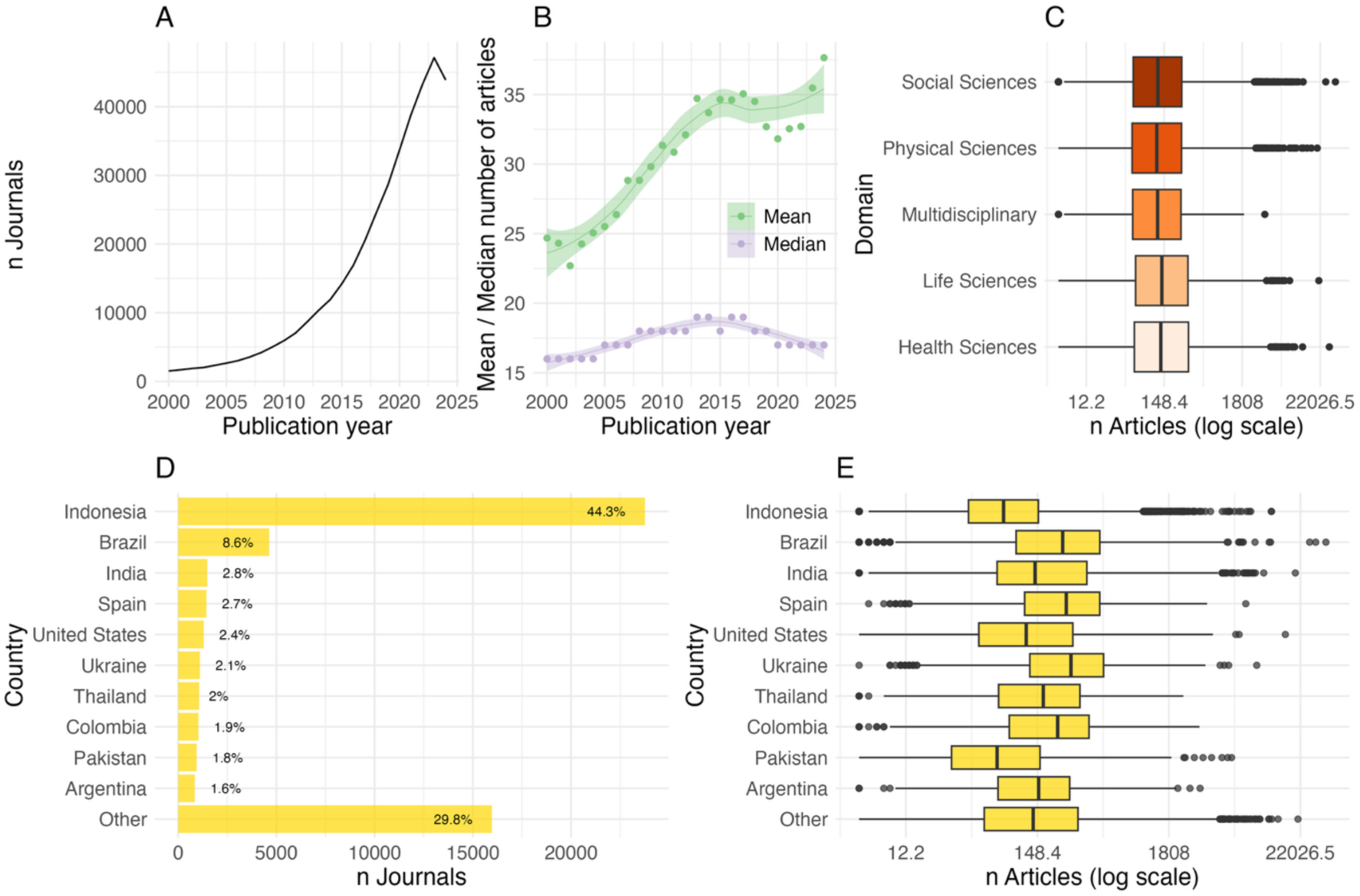

**Figure 1. Journals Using OJS (2000-2024).** (A) Number of OJS journals over time. (B) Mean and median number of publications in OJS journals over time. (C) Distribution of the number of publications in OJS journals, by domain (log scale). Journal domain is assigned using the most frequent domain for articles published in a given journal (if no domain accounts for at least 50% of the publications, the journal is considered multidisciplinary). (D) Number of OJS journals, by country. (E) Distribution of the number of publications in OJS journals, by country (log scale). **Note**: For figures D and E, the top 10 countries are shown, while all other countries are grouped into the category “Other”. See Figure S3 for an analogous description of OpenAlex journals.

Compared to those indexed in OpenAlex, articles published in JUOJS are more likely to belong to the social sciences and arts and humanities—and to a lesser extent, agricultural and biological sciences and business, management and accounting (Figure 2A). Conversely, publications in fields such as physics and astronomy, materials science, chemical engineering, and biochemistry, genetics and molecular biology are better represented in OpenAlex. Although our results reflect the position of English as the dominant language of science (Gordin, 2015), OJS appears to contribute to linguistic diversity in science, as only 61.6% of publications are written in English, compared to 89.7% for OpenAlex (Figure 2B). The greater degree of multilingualism in OJS is consistent with its disciplinary specialization, given that the social sciences are more frequently discussed in languages other than English, as their objects of study often make them more locally grounded (Gingras & Khelfaoui, 2025; Vessuri et al., 2014).

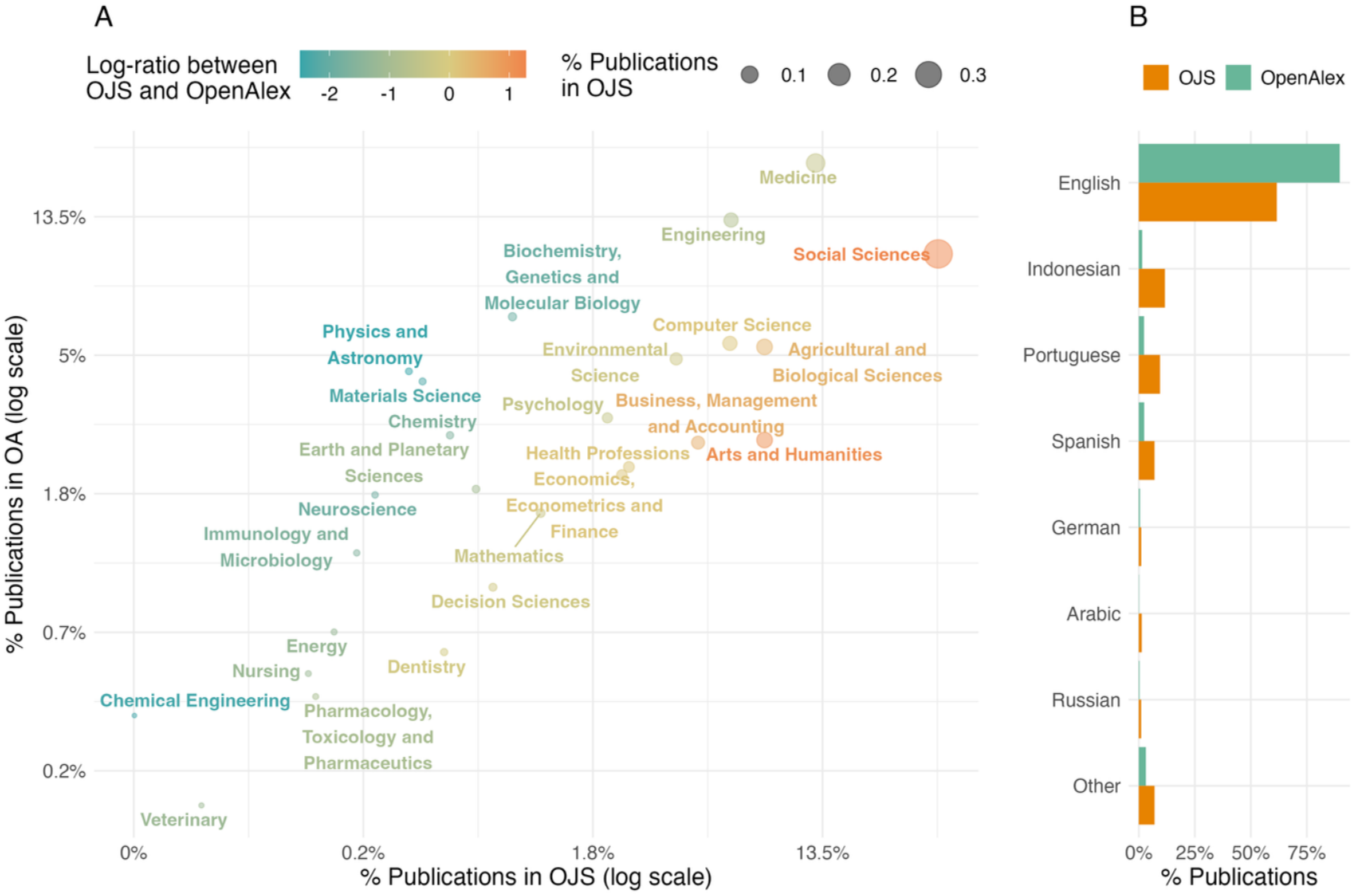

**Figure 2. Field and language composition of publications using OJS compared to OpenAlex (2000-2024).** (A) Percentage of articles in OJS (axis x) and OpenAlex (excluding OJS publications indexed in OpenAlex) (axis y), by field. Colour represents the log-ratio between the proportion of publications in OJS and OpenAlex: a positive (negative) value means the field is more (less) frequent in OJS than in OpenAlex. (B) Percentage of articles in OJS and OpenAlex (excluding OJS publications indexed in OpenAlex), by language.

The lower proportion of English-language publications in OJS can be mostly attributed to the greater share of Indonesian, Portuguese, and Spanish, as well as other smaller languages—those below the 1% threshold in OJS (Figure 2B). Although Figure 2 displays aggregate results for the 2000-2024 period, other studies have shown that the proportion of publications in English in OpenAlex has decreased over time, while Indonesian, Portuguese, and Spanish are the fastest-growing languages (Pradier, Céspedes, & Larivière, 2026). This literature points to a broader trend toward increasing visibility of scholarly communication in languages other than English, with OJS further contributing to multilingualism in scientific output.

OJS also contributes to the geographic diversity of scholarly communication by providing a publishing infrastructure that supports scientific communities whose research is less visible in bibliometric databases. For instance, publications from journals based in the US account for 32.2% of publications indexed in OpenAlex (Figure S4), but only 22.6% when OpenAlex and OJS are combined—a relative decline of 29.6% in their participation (Figure 3). Conversely, OJS contributes to the dissemination of output originating from scientific communities in Latin America, parts of Africa, and Southeast Asia, which account for a substantially larger share of publications when OpenAlex and OJS are combined.

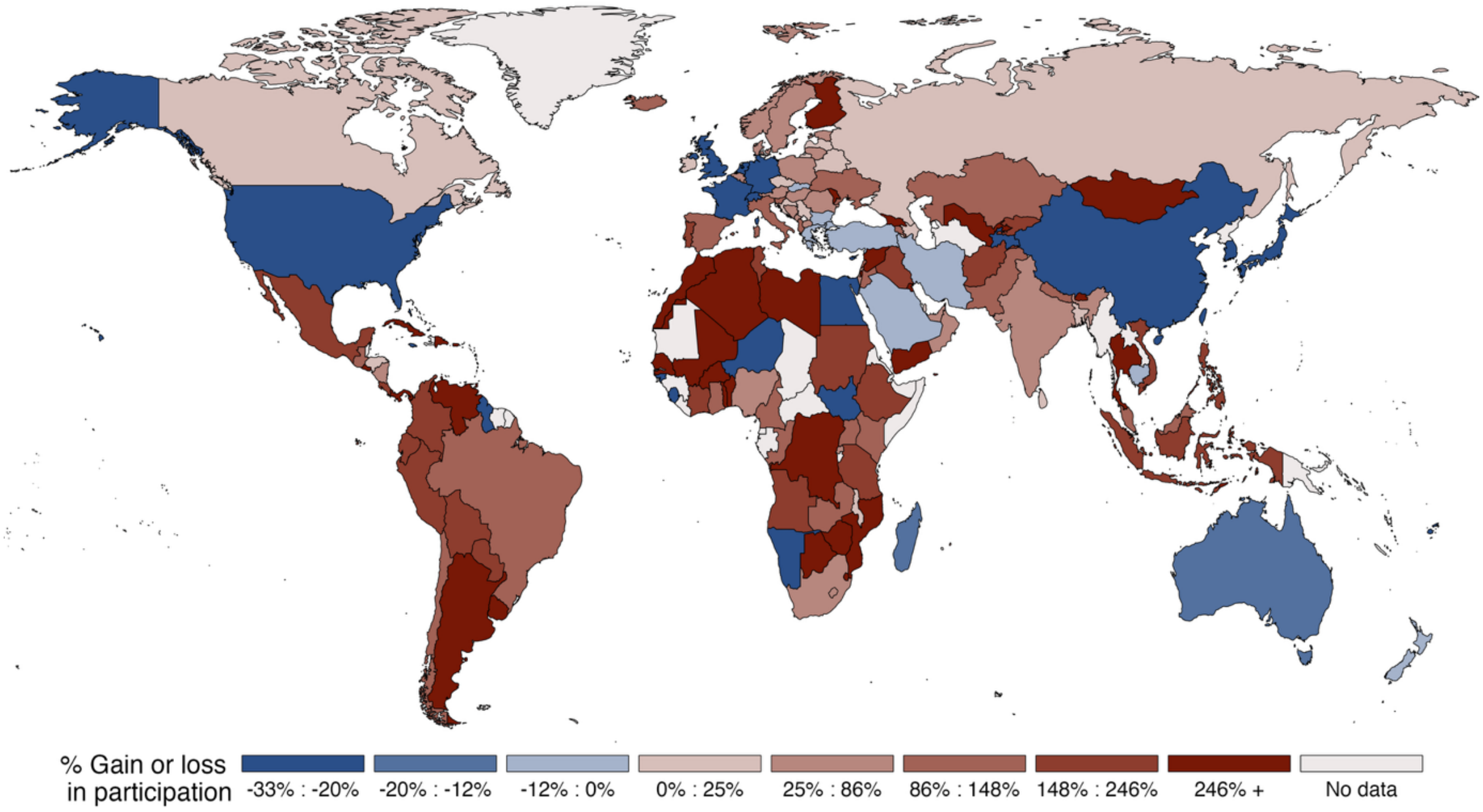

**Figure 3. Publications using OJS around the world (2000-2024)**. Country-level gain or loss in publication share after combining OJS and OpenAlex records, relative to OpenAlex’s distribution across countries (excluding OJS publications indexed in OpenAlex). Publications are assigned to the country where their journal is published.

In line with Fishberg et al. (2024), our results also illustrate important differences within the Global North. While scientific communities in the US, UK, France, Germany, the Netherlands, and Switzerland make relatively little use of OJS, journals from Canada and most of Southern, Northern, and Eastern Europe benefit from the OJS infrastructure. A similar pattern emerges in Asia, highlighting the region’s internal heterogeneity. China’s strong presence in OpenAlex reflects its increasingly prominent position in the global scientific system (Xie et al., 2014), despite the persistence of language-related barriers (Zhou & Leydesdorff, 2006). By contrast, Indonesia’s strong reliance on OJS most likely reflects this country’s commitment to open access publishing (Huskisson, 2025; Van Noorden, 2019).

To better understand JUOJS’ contribution to the scientific field, we provide a description of the topic space that results from combining a random sample of OpenAlex publications and the complete OJS corpus (Figure 4). In this figure, topics are classified according to two variables: the proportion of OJS publications and the proportion of articles published in journals based in the Global North (Europe, North America, Australia, or New Zealand). Each variable is divided into three equal quantiles (low, middle, and high), resulting in nine categories defined by the combination of their values on both dimensions. Each of these categories is represented by a distinct colour, highlighting patterns of concentration across the topic space. Supplementary Figure S5 provides the values of both variables for each topic. Rather than revealing a simple opposition between OJS and Global North journals, the topic space suggests that JUOJS play two distinct roles within the scholarly communication system. These journals contribute to research agendas that are already well established within the Global North, and also provide publication venues for new research agendas that are weakly represented in the Global North.

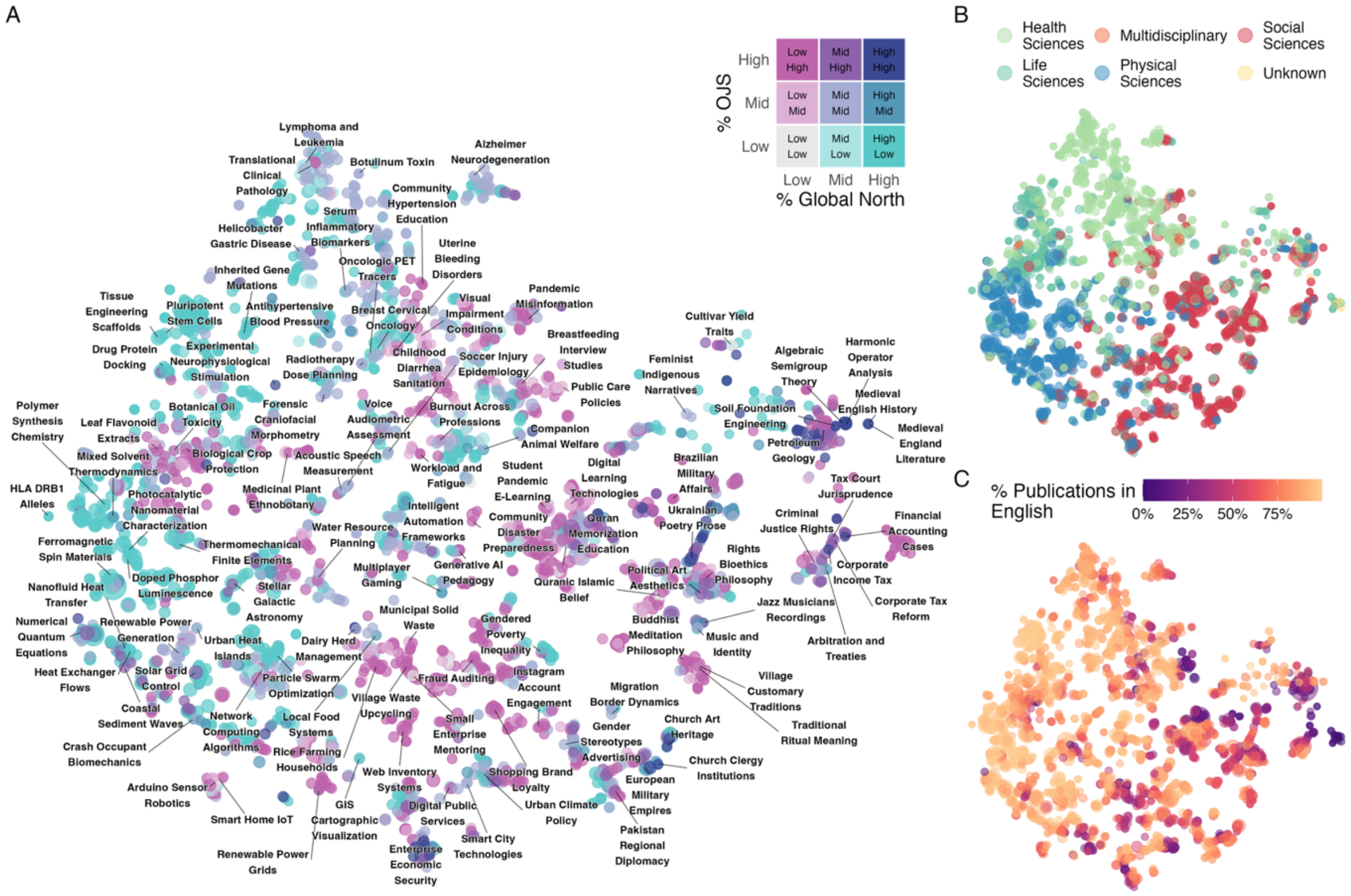

**Figure 4. JUOJS in the topic space**. All panels show a two-dimensional representation of the topic space obtained by applying PCA and t-SNE, where size represents each topic’s number of publications. (A) Bivariate distribution of the proportion of publications published in a JUOJS or a journal based in the Global North (Europe, North America, Australia, or New Zealand). (B) OpenAlex’s dominant disciplinary classification for each topic. (C) Proportion of publications written in English for each topic. **Note**: Panels B and C contextualize the interpretation of Panel A, as they show the global structure of the topic space in terms of its linguistic and disciplinary composition. While a selection of illustrative topics is labeled in Panel A, a detailed interactive representation of the topic space can be found at https://vlab.ebsi.umontreal.ca/ojs_app/.

A first group of topics illustrates how JUOJS complement, rather than replace, other publications. Several topics exhibit simultaneously high participation in JUOJS and high representation in Global North journals, showing that OJS is widely adopted by journals based in the Global North. Examples include *Corporate Income Tax* (94.0% JUOJS; 71.7% Global North journals), *Jazz Musicians Recordings* (88.9%; 74.7%), and *Soil Foundation Engineering* (97.4%; 76.9%). This pattern is even more pronounced in humanities topics such as *Medieval English History* and *Medieval England Literature*, where virtually all publications appear in JUOJS while nearly all their publications also appear in Global North journals.

A second set of topics highlights the importance of JUOJS for research agendas that receive comparatively limited attention from Global North journals, particularly in the social sciences. Topics such as *Village Waste Upcycling* (84.2%; 3%), *Rights Bioethics Philosophy* (77.1%; 35.6%), *Pakistan Regional Diplomacy* (95.6%; 30.3%), *Urban Climate Policy* (92.8%; 39%), *Rice Farming Households* (78.6%; 12.1%), and *Buddhist Meditation Philosophy* (94.4%; 10.4%) combine high OJS participation with relatively low representation in Global North publishing. These topics are frequently connected to specific social, political, cultural, or institutional contexts. While some of these topics exhibit a low proportion of publications in English (e.g., *Village Waste Upcycling*), this is not always the case (e.g., *Urban Climate Policy*).

In the physical sciences, Global North journals dominate research areas associated with lab-intensive science. Topics such as *Ferromagnetic Spin Materials* (92.3% Global North journals; 0.1% JUOJS), *Photocatalytic Nanomaterial Characterization* (87.3%; 0.6%), and *Nanofluid Heat Transfer* (81.9%; 16.2%) are characterized by an almost universal use of English and very limited participation by JUOJS. By contrast, OJS participation increases substantially in applied topics, including *Renewable Power Grids* (86.2% JUOJS; 53.4% English) and *Urban Heat Islands* (49.2% JUOJS; 75.6% English), where the proportions of publications written in English are lower than in the lab-intensive topics discussed above. Taken together, these patterns suggest that JUOJS become increasingly important in the physical sciences when research addresses technological or environmental problems with local implementations or policy relevance.

A similar pattern emerges within the life sciences. Lab- and capital-intensive molecular and biomedical research remains concentrated in Global North journals—including topics such as *Pluripotent Stem Cells* (91.5% Global North journals), *Inherited Gene Mutations* (84.0%), and *Drug Protein Docking* (83.4%). Conversely, JUOJS account for the vast majority of output in agricultural and natural product research, such as *Biological Crop Protection* (99.4% JUOJS), *Botanical Oil Toxicity* (97.3%), *Medicinal Plant Ethnobotany* (73.8%), and *Leaf*

*Flavonoid Extracts* (66.0%). Unlike many OJS-heavy topics in the social sciences and humanities, publications in these biological and agricultural areas are predominantly written in English, showing that high OJS participation outside the Global North does not always coincide with non-English publishing.

The health sciences illustrate the diversity of ways in which JUOJS and Global North publishing coexist. Many topics occupy an intermediate position, with substantial participation from both JUOJS and Global North journals, including *Alzheimer Neurodegeneration* (39.4% JUOJS; 64.8% Global North journals), *Helicobacter Gastric Disease* (37.7%; 66.7%), and *Botulinum Toxin* (33.3%; 67.3%). Here, JUOJS appear to complement an already established publication ecosystem rather than creating an alternative one. Yet a clear distinction emerges between technologically intensive biomedical research and population health research. Topics such as *Oncologic PET Tracers* (83.1% Global North journals), *Serum Inflammatory Biomarkers* (74.9%), and *Translational Clinical Pathology* (71.4%) remain concentrated in Global North journals, whereas *Childhood Diarrhea Sanitation* (86.3% JUOJS), *Workload and Fatigue* (74.2%), and *Pandemic Misinformation* (96.1%) are more strongly represented in JUOJS. This pattern suggests that JUOJS play a particularly important role in disseminating research addressing public health, where the proportion of publications in English is lower.

## Discussion

Our results show that OJS allows for research communities across multiple regions to contribute to science using a platform they control, and without having to adapt their dissemination language and research agendas to those found in commercial publishing circuits. Specifically, scientific communities in Latin America, Africa, and Southeast Asia rely strongly on open publication infrastructures to share their research. Consistent with previous research (Di Césare & Robinson-Garcia, 2026a; Khanna et al., 2022), our findings provide further evidence that the commercial publication and indexing infrastructures that have been used to describe and understand science since the advent of bibliometrics present a highly inaccurate picture of scientific activity concentrated mainly in the commercial publishing infrastructure of the Global North. By looking at an inclusive database like OpenAlex alongside metadata from a widely-used non-commercial infrastructure like OJS, our study documents the sustained activity by scholarly communities worldwide. Importantly, our findings suggest that the segment of scholarly output diffused through these non-mainstream academic circuits is diverse and complex, as these publications support the development of new research agendas and contribute new perspectives to existing debates.

Our study is not without limitations. First, metadata in both OpenAlex and PKP are constantly in flux, with varying degrees of completeness and accuracy, a limitation that has been extensively documented for OpenAlex (Alperin et al., 2024; Culbert et al., 2025). To address this limitation, we restricted our analyses to the subset of records for which we had the highest confidence, thus limiting the scope of the study. Second, although our analysis is global in scope, understanding the publishing ecosystems identified here ultimately requires closer attention to contextual and disciplinary factors. Future research could therefore complement our findings through in-depth analyses of the role that open publishing infrastructures play in specific countries, regions, or disciplines. Finally, as JUOJS become increasingly incorporated into bibliometric databases (Meyer, 2026), examining their position within citation networks will be essential for understanding how different scholarly communities contribute to shared research agendas, as well as how the research agendas introduced by JUOJS inform and interact with those of mainstream publications.

Although non-mainstream academic circuits have been studied in depth in specific regions—for instance in Latin America (Pradier et al., 2025; Pradier, Kozlowski, et al., 2026), Finland (Pölönen et al., 2020), and Canada (Pradier, Céspedes, Bellen, et al., 2026)—our study provides a global characterization of this segment of scientific knowledge. Our findings suggests that JUOJS’ communication function frequently goes beyond *knowledge gap-filling* (Chavarro et al., 2017), as these journals occupy distinct regions of the topic space but also overlap with non-OJS journals. JUOJS contribute to the global scholarly record along two complementary dimensions: thematic expansion, by sustaining research agendas scarcely represented elsewhere, and participatory and communicative expansion, as they widen the geographic, linguistic, and institutional range of communities contributing to topics that are well-represented in mainstream publications. However, our results do not follow a simple North-South divide: countries in the Global North such as Canada and much of Southern, Northern, and Eastern Europe also benefit from the OJS infrastructure.

While these findings indicate that JUOJS simultaneously broaden and complement the mainstream scholarly record, the extent to which these shared research agendas differ in their perspectives, cited literature, and methodological approaches remains a question for further research. Another unresolved issue is the “locality” of the research being performed: while lab-based fields remain concentrated in English-language and non-OJS journals, JUOJS play a major role across the social sciences, humanities, agriculture, public health, and engineering. These patterns may reflect differences in funding, infrastructure, and evaluation pressures rather than whether a field is “universal” or “tied to place” (cf. Chavarro et al., 2017).

JUOJS publish a body of literature that differs from non-OJS journals in OpenAlex in terms of language, field, and place of publication. Given OpenAlex’s inclusive nature, this difference would likely have been substantially larger if measured against databases often used in research evaluation systems, such as Web of Science or Scopus (Khanna et al., 2022; Mongeon & Paul-Hus, 2016). In line with prior evidence on database coverage, we show that the scholarly record assembled from mainstream infrastructures omits a distinct segment of knowledge production, concentrated in regions, languages, and fields that those infrastructures have historically underserved.

Yet, expanding the scope of scientific knowledge does not necessarily achieve recognition, as it remains determined by geographic and linguistic hierarchies (Beigel, 2014). Whether knowledge is considered legitimate—or marginal—depends on the context and social identity of its producers (Akena, 2012, p. 600). Scientific knowledge published in English and in the Global North enjoys the greatest visibility and recognition, is disproportionately represented in bibliometric databases used for research evaluation (Asubiaro et al., 2024; Mongeon & Paul-Hus, 2016; Pradier, Kozlowski, et al., 2026), and receives a disproportionate share of citations (Gomez et al., 2022; Pradier, Céspedes, & Larivière, 2026). As a result, such knowledge is often perceived as universally valid, as illustrated by the fact that papers from these countries are less likely to specify the country they studied than their counterparts from the Global South (Castro Torres & Alburez-Gutierrez, 2022).

Overlooking the scientific output that circulates outside these dominant scientific communities is detrimental to the development of scientific knowledge, as it introduces geographic, linguistic, and thematic biases (Amano et al., 2016). This may lead studies to conclusions that cannot be effectively applied in local contexts (Hunter et al., 2021), or easily communicated to the general public and policy makers in non-Anglophone environments (Amano et al., 2016; Curry & Lillis, 2014). By broadening the range of legitimate questions, perspectives, and objects of scientific inquiry, journals using non-commercial publishing infrastructures contribute to reducing these gaps and biases in our understanding of the world.

Disseminating research outside mainstream academic circuits, however, is often discouraged by current research evaluation systems. When evaluation systems assess researchers by their publications in high-impact ‘international’ English-language journals (Chavarro et al., 2018), they undermine non-English academic circuits developed in their own countries, the journals they contain, and the nationally-relevant research they disseminate. This phenomenon has been well-documented for Latin America (Beigel, 2022; Salatino & López Ruiz, 2021), Eastern Europe (Hladchenko, 2022; Kosyakov & Guskov, 2022), China (Shu et al., 2022), Indonesia (Fry et al., 2023), and South Africa (Tomaselli, 2018), among others. This can lead to goal displacement, where meeting the assessment criteria—in this case, publishing in high-impact journals—becomes an end in itself, encouraging researchers to adapt the language, topics, or methods of their work to align with prevailing evaluation criteria (Rijcke et al., 2016).

However, the unintended consequences of quantitative research assessment can be mitigated through policies that strengthen and recognize independent publications and multilingual communication. Latin America provides one example: regional initiatives to professionalize scientific publishing and improve the international standing of local journals (Beigel, 2025) have supported the development of locally situated research agendas (Pradier et al., 2025) and an exceptionally multilingual publishing landscape (Pradier, Céspedes, & Larivière, 2026). Similar debates are now emerging elsewhere, including China (Shu et al., 2022). Low-barrier infrastructures like OJS can create the capacity for thematic and participatory forms of expansion, while national evaluation regimes, funding structures, and institutional priorities may determine how that capacity is used and valued across regions.

## Conclusion

The current configuration of the scholarly publishing landscape, dominated by commercial publishers from the Global North, does not adequately serve the interests of all research communities (Beigel et al., 2025). Our analysis of JUOJS offers a view of the topics, disciplines, languages, and countries that are missing. Yet this ecosystem is under pressure: companion work on JUOJS finds modest budgets and substantial reliance on unpaid labor alongside self-governance. However, these studies also find that JUOJS exhibit high self-reported confidence in continued operation (Alperin et al., 2026; Chtena et al., 2026), which is at odds with the fragility often attributed to community-driven open access (Bosman et al., 2021).

Our results suggest that independent infrastructures that lower barriers to scholarly publishing are associated with greater epistemic, linguistic, and geographic diversity in knowledge production. This is, in our view, enough evidence to warrant policies that provide further support to strengthen their operations. As more of these journals—and the diverse knowledge they contain—find their way to indexing services (Chavarro et al., 2025; Meyer, 2026), the biggest obstacle that remains is the development of science policies that recognize and value the diversity they bring.

### Data availability

The scripts used for this study are publicly available at: https://github.com/caropradier/ojs_topics. Detailed results are published at: https://vlab.ebsi.umontreal.ca/ojs_app/. OpenAlex data is openly available.

### Funding

The authors acknowledge funding from the Social Science and Humanities Research Council of Canada Pan-Canadian Knowledge Access Initiative Grant (Grant Number 1007-2023-0001), and the Fonds de recherche du Québec—Société et Culture through the Programme d'appui aux Chaires UNESCO (Grant Number 338828). Carolina Pradier acknowledges funding from the Fonds de recherche du Québec (Grant Number 362184).

### Competing Interests

Two of the authors are associated with the Public Knowledge Project, developer of Open Journal Systems (JPA is the Scientific Director and DC is a research associate).

## References

Akena, F. A. (2012). Critical Analysis of the Production of Western Knowledge and Its Implications for Indigenous Knowledge and Decolonization. *Journal of Black Studies*, *43*(6), 599–619. https://doi.org/10.1177/0021934712440448

Alatas, S. F. (2022). Political Economies of Knowledge Production: On and Around Academic Dependency. *Journal of Historical Sociology*, *35*(1), 14–23. https://doi.org/10.1111/johs.12362

Alatas, S. H. (2000). Intellectual Imperialism: Definition, Traits, and Problems. *Asian Journal of Social Science*, *28*(1), 23–45. https://doi.org/10.1163/030382400X00154

Alperin, J. P., Bakioglu, M., & Chtena, N. (2026). *Who Can Afford Not to Charge for Open Access? Funding, Staffing, and Sustainability Among Journals Using Open Journal Systems*. MetaArXiv. https://doi.org/https://doi.org/10.31222/osf.io/43r8z_v1

Alperin, J. P., Portenoy, J., Demes, K., Larivière, V., & Haustein, S. (2024). *An analysis of the suitability of OpenAlex for bibliometric analyses* (arXiv:2404.17663). arXiv. https://doi.org/10.48550/arXiv.2404.17663

Amano, T., González-Varo, J. P., & Sutherland, W. J. (2016). Languages Are Still a Major Barrier to Global Science. *PLOS Biology*, *14*(12), e2000933. https://doi.org/10.1371/journal.pbio.2000933

Asubiaro, T., Onaolapo, S., & Mills, D. (2024). Regional disparities in Web of Science and Scopus journal coverage. *Scientometrics*, *129*(3), 1469–1491. https://doi.org/10.1007/s11192-024-04948-x

Beigel, F. (2014). Publishing from the periphery: Structural heterogeneity and segmented circuits. The evaluation of scientific publications for tenure in Argentina’s CONICET. *Current Sociology*, *62*(5), 743–765. https://doi.org/10.1177/0011392114533977

Beigel, F. (2022). Multilingüismo y bibliodiversidad en América Latina. In D. Bentivegna, J. del Valle, M. Niro, & L. Villa (Eds.), *Anuario de Glotopolítica Núm. 5* (pp. 119–132). Tipográfica. https://glotopolitica.com/aglo5/beigel/

Beigel, F. (2025). The transformative relation between publishers and editors: Research quality and academic autonomy at stake. *Quantitative Science Studies*, *6*, 154–170. https://doi.org/10.1162/qss_a_00343

Beigel, F., Brockington, D., Crosetto, P., Derrick, G., Fyfe, A., Barreiro, P. G., Hanson, M. A., Haustein, S., Larivière, V., Noe, C., Pinfield, S., & Wilsdon, J. (2025). *The Drain of Scientific Publishing* (arXiv:2511.04820). arXiv. https://doi.org/10.48550/arXiv.2511.04820

Bosman, J., Frantsvåg, J. E., Kramer, B., Langlais, P.-C., & Proudman, V. (2021). *OA Diamond Journals Study. Part 1: Findings*. *OPERAS*. https://doi.org/10.5281/zenodo.4558704

Castro Torres, A. F., & Alburez-Gutierrez, D. (2022). North and South: Naming practices and the hidden dimension of global disparities in knowledge production. *Proceedings of the National Academy of Sciences*, *119*(10), e2119373119. https://doi.org/10.1073/pnas.2119373119

Céspedes, L., Kozlowski, D., Pradier, C., Sainte-Marie, M. H., Shokida, N. S., Benz, P., Poitras, C., Ninkov, A. B., Ebrahimy, S., Ayeni, P., Filali, S., Li, B., & Larivière, V. (2025). Evaluating the linguistic coverage of OpenAlex: An assessment of metadata accuracy and completeness. *Journal of the Association for Information Science and Technology*, *76*(6), 884–895. https://doi.org/10.1002/asi.24979

Chavarro, D., Alperin, J. P., & Willinsky, J. (2025). On the open road to universal indexing: OpenAlex and Open Journal Systems. *Quantitative Science Studies*, *6*, 1039–1058. https://doi.org/10.1162/QSS.a.17

Chavarro, D., Ràfols, I., & Tang, P. (2018). To what extent is inclusion in the Web of Science an indicator of journal ‘quality’? *Research Evaluation*, *27*(2), 106–118. https://doi.org/10.1093/reseval/rvy001

Chavarro, D., Tang, P., & Ràfols, I. (2017). Why researchers publish in non-mainstream journals: Training, knowledge bridging, and gap filling. *Research Policy*, *46*(9), 1666–1680. https://doi.org/10.1016/j.respol.2017.08.002

Chtena, N., Pasquetto, I. V., Fleerackers, A., Pinfield, S., Benson Marshall, M., & Alperin, J. P. (2026). How moderation makes science: Precautionary valuation and boundary-making in the early circulation of research. *Engaging Science, Technology, and Society*, *12*, 1–27.

Collyer, F. M. (2018). Global patterns in the publishing of academic knowledge: Global North, global South. *Current Sociology*, *66*(1), 56–73. https://doi.org/10.1177/0011392116680020

Culbert, J. H., Hobert, A., Jahn, N., Haupka, N., Schmidt, M., Donner, P., & Mayr, P. (2025). Reference coverage analysis of OpenAlex compared to Web of Science and Scopus. *Scientometrics*, *130*(4), 2475–2492. https://doi.org/10.1007/s11192-025-05293-3

Curry, M. J., & Lillis, T. M. (2014). Strategies and tactics in academic knowledge production by multilingual scholars. *Education Policy Analysis Archives*, *22*(32), 1–28. https://doi.org/10.14507/epaa.v22n32.2014

Di Césare, V., & Robinson-Garcia, N. (2026a). Presence and visibility of local journals in international scientific databases. *Scientometrics*, *131*(10), 7695–7723. https://doi.org/10.1007/s11192-026-05810-y

Di Césare, V., & Robinson-Garcia, N. (2026b). What is local research? Towards a multidimensional framework linking theory and methods. *Research Evaluation*, *35*, rvag045. https://doi.org/10.1093/reseval/rvag045

Di Césare, V., Robinson-Garcia, N., & Costas, R. (2026). *Operationalising journals’ communication functions through citation patterns and local dimensions*. 30th Annual International Conference on Science and Technology Indicators (STI-ENID). https://doi.org/10.5281/zenodo.22745068

Edgar, B. D., & Willinsky, J. (2010). A Survey of the Scholarly Journals Using Open Journal Systems. *OJS på dansk*, *1*(1). https://doi.org/10.7146/ojssb.v1i1.2707

Feng, F., Yang, Y., Cer, D., Arivazhagan, N., & Wang, W. (2022). Language-agnostic BERT Sentence Embedding. In S. Muresan, P. Nakov, & A. Villavicencio (Eds.), *Proceedings of the 60th Annual Meeting of the Association for Computational Linguistics (Volume 1: Long Papers)* (pp. 878–891). Association for Computational Linguistics. https://doi.org/10.18653/v1/2022.acl-long.62

Fishberg, R., Larsen, A. G., & Kropp, K. (2024). The ‘where’ of EU social science collaborations: How epistemic inequalities and geopolitical power asymmetries persist in research about Europe. *The Sociological Review*, *72*(5), 975–997. https://doi.org/10.1177/00380261231201473

Fry, C. V., Lynham, J., & Tran, S. (2023). Ranking researchers: Evidence from Indonesia. *Research Policy*, *52*(5), 104753. https://doi.org/10.1016/j.respol.2023.104753

Gingras, Y., & Khelfaoui, M. (2025). The relative (in)visibility of sociologists in the French, American, British, and German national fields (1970–2018). *Social Science Information*, *64*, 05390184251317451. https://doi.org/10.1177/05390184251317451

Gomez, C. J., Herman, A. C., & Parigi, P. (2022). Leading countries in global science increasingly receive more citations than other countries doing similar research. *Nature Human Behaviour*, *6*(7), 919–929. https://doi.org/10.1038/s41562-022-01351-5

Gordin, M. D. (2015). *Scientific Babel: How Science Was Done Before and After Global English*. University of Chicago Press. https://doi.org/10.7208/chicago/9780226000329.001.0001

Grootendorst, M. (2022). *BERTopic: Neural topic modeling with a class-based TF-IDF procedure* (arXiv:2203.05794). arXiv. https://doi.org/10.48550/arXiv.2203.05794

Hladchenko, M. (2022). Implications of Publication Requirements for the Research Output of Ukrainian Academics in Scopus in 1999–2019. *Journal of Data and Information Science*, *7*(3), 71–93. https://doi.org/10.2478/jdis-2022-0016

Hunter, N. B., North, M. A., & Slotow, R. (2021). The marginalisation of voice in the fight against climate change: The case of Lusophone Africa. *Environmental Science & Policy*, *120*, 213–221. https://doi.org/10.1016/j.envsci.2021.03.012

Huskisson, M. (2025, January 23). Guest Post: Reflections from The Munin Conference Part Three – Measuring Impact. *The Scholarly Kitchen*. https://scholarlykitchen.sspnet.org/2025/01/23/guest-post-reflections-from-the-munin-conference-part-three-measuring-impact/

Khanna, S., Ball, J., Alperin, J. P., & Willinsky, J. (2022). Recalibrating the scope of scholarly publishing: A modest step in a vast decolonization process. *Quantitative Science Studies*, *3*(4), 912–930. https://doi.org/10.1162/qss_a_00228

Kobak, D., & Linderman, G. C. (2021). Initialization is critical for preserving global data structure in both t-SNE and UMAP. *Nature Biotechnology*, *39*(2), 156–157. https://doi.org/10.1038/s41587-020-00809-z

Kosyakov, D., & Guskov, A. (2022). Reasons and consequences of changes in Russian research assessment policies. *Scientometrics*, *127*(8), 4609–4630. https://doi.org/10.1007/s11192-022-04469-5

Kozlowski, D., Pradier, C., & Benz, P. (2026). Generative AI for automatic topic labelling. *The Canadian Journal of Information and Library Science*, *49*(2), 26–34. https://doi.org/10.5206/cjils-rcsib.v49i2.24099

Krause, M. (2016). ‘Western Hegemony’ in the Social Sciences: Fields and Model Systems. *The Sociological Review*, *64*(2_suppl), 194–211. https://doi.org/10.1111/2059-7932.12008

Kubota, R. (2020). Confronting Epistemological Racism, Decolonizing Scholarly Knowledge: Race and Gender in Applied Linguistics. *Applied Linguistics*, *41*(5), 712–732. https://doi.org/10.1093/applin/amz033

Kulczycki, E., Alonso-Gamboa, J. O., Beigel, F., Digiampietri, L., Laakso, M., Pölönen, J., Taşkın, Z., & Cuartas, G. V. (2026). Beyond the Oligopoly: Scholarly Journal Publishing Landscapes in Latin America and Europe. *Journal of Data and Information Science*, *11*(3), 490–508. https://doi.org/10.1515/jdis-2025-0440

Larivière, V., Haustein, S., & Mongeon, P. (2015). The Oligopoly of Academic Publishers in the Digital Era. *PLOS ONE*, *10*(6), e0127502. https://doi.org/10.1371/journal.pone.0127502

Maddi, A., Maisonobe, M., & Boukacem-Zeghmouri, C. (2025). Geographical and disciplinary coverage of open access journals: OpenAlex, Scopus, and WoS. *PLOS ONE*, *20*(4), e0320347. https://doi.org/10.1371/journal.pone.0320347

Maricato, J. de M., Mazoni, A., Mugnaini, R., Packer, A. L., & Costas, R. (2023, April 21). *SciELO as an open scientometric research infrastructure: General discussion of coverage in OpenAlex, WoS, Scopus and Dimensions*. 27th International Conference on Science, Technology and Innovation Indicators (STI 2023). https://dapp.orvium.io/deposits/6442c231903ef57acd6dc640/view

Meyer, C. (2026, October 14). OpenAlex covers nearly every OJS journal. *OpenAlex Blog*. https://blog.openalex.org/openalex-covers-nearly-every-ojs-journal/

Mongeon, P., & Paul-Hus, A. (2016). The journal coverage of Web of Science and Scopus: A comparative analysis. *Scientometrics*, *106*(1), 213–228. https://doi.org/10.1007/s11192-015-1765-5

Nazarovets, M., Laakso, M., & Taşkın, Z. (2026). University journals in the global academic publishing landscape: Mapping over 19,000 diverse titles based on Ulrichsweb data. *Scientometrics*, *131*(1), 703–731. https://doi.org/10.1007/s11192-025-05535-4

Pölönen, J., Laakso, M., Guns, R., Kulczycki, E., & Sivertsen, G. (2020). Open access at the national level: A comprehensive analysis of publications by Finnish researchers. *Quantitative Science Studies*, *1*(4), 1396–1428. https://doi.org/10.1162/qss_a_00084

Pradier, C., Céspedes, L., Bellen, S. van, Alperin, J. P., & Larivière, V. (2026). Who Needs National Journals? Dissemination Strategies in Canadian Scholarly Communication. *The Canadian Journal of Information and Library Science*, *49*(2), 49–69. https://doi.org/10.5206/cjils-rcsib.v49i2.24726

Pradier, C., Céspedes, L., & Larivière, V. (2026). How multilingual is scholarly communication? Mapping the global distribution of languages in publications and citations. *Journal of the Association for Information Science and Technology*, *77*(5), 699–713. https://doi.org/10.1002/asi.70055

Pradier, C., Kozlowski, D., Mazoni, A. F., & Larivière, V. (2026). Language hierarchies and gender inequalities: The coverage of OpenAlex and the Web of Science. *Research Evaluation*, *35*, rvag062. https://doi.org/10.1093/reseval/rvag062

Pradier, C., Kozlowski, D., Shokida, N. S., & Larivière, V. (2025). Science for whom? The influence of the regional academic circuit on gender inequalities in Latin America. *Journal of the Association for Information Science and Technology*, *76*(5), 790–802. https://doi.org/10.1002/asi.24972

Priem, J., Piwowar, H., & Orr, R. (2022). *OpenAlex: A fully-open index of scholarly works, authors, venues, institutions, and concepts* (arXiv:2205.01833). arXiv. https://doi.org/10.48550/arXiv.2205.01833

Rijcke, S. de, Wouters, P. F., Rushforth, A. D., Franssen, T. P., & Hammarfelt, B. (2016). Evaluation practices and effects of indicator use—A literature review. *Research Evaluation*, *25*(2), 161–169. https://doi.org/10.1093/reseval/rvv038

Salatino, M., & López Ruiz, O. J. (2021). El fetichismo de la indexación. Una crítica latinoamericana a los regímenes de evaluación de la ciencia mundial. *CTS: Revista iberoamericana de ciencia, tecnología y sociedad*, *16*(46), 73–100.

Shu, F., Liu, S., & Larivière, V. (2022). China’s Research Evaluation Reform: What are the Consequences for Global Science? *Minerva*, *60*(3), 329–347. https://doi.org/10.1007/s11024-022-09468-7

Tomaselli, K. G. (2018). Perverse incentives and the political economy of South African academic journal publishing. *South African Journal of Science*, *114*(11/12). https://doi.org/10.17159/sajs.2018/4341

van Bellen, S., Alperin, J. P., & Larivière, V. (2025). Scholarly publishing’s hidden diversity: How exclusive databases sustain the oligopoly of academic publishers. *PLOS ONE*, *20*(6), e0327015. https://doi.org/10.1371/journal.pone.0327015

Van Noorden, R. (2019). Indonesia tops open-access publishing charts. *Nature*. https://doi.org/10.1038/d41586-019-01536-5

Vessuri, H., Guédon, J.-C., & Cetto, A. M. (2014). Excellence or quality? Impact of the current competition regime on science and scientific publishing in Latin America and its implications for development. *Current Sociology*, *62*(5), 647–665. https://doi.org/10.1177/0011392113512839

Wani, A. A. (2025). Comprehensive review of dimensionality reduction algorithms: Challenges, limitations, and innovative solutions. *PeerJ Computer Science*, *11*, e3025. https://doi.org/10.7717/peerj-cs.3025

Willinsky, J. (2006). *The access principle: The case for open access to research and scholarship*. MIT Press.

Xie, Y., Zhang, C., & Lai, Q. (2014). China’s rise as a major contributor to science and technology. *Proceedings of the National Academy of Sciences*, *111*(26), 9437–9442. https://doi.org/10.1073/pnas.1407709111

Xie-Gupta, V. (2026). Bibliometric (in)visibilities in the global social sciences: Revisiting regional dynamics across Web of Science, Scopus, and OpenAlex (1980–2023). *Current Sociology*, 00113921261434021. https://doi.org/10.1177/00113921261434021

Zhou, P., & Leydesdorff, L. (2006). The emergence of China as a leading nation in science. *Research Policy*, *35*(1), 83–104. https://doi.org/10.1016/j.respol.2005.08.006

# Supporting Information for
*The contribution of open publishing infrastructures to the scholarly record: Open Journal Systems as a case study*

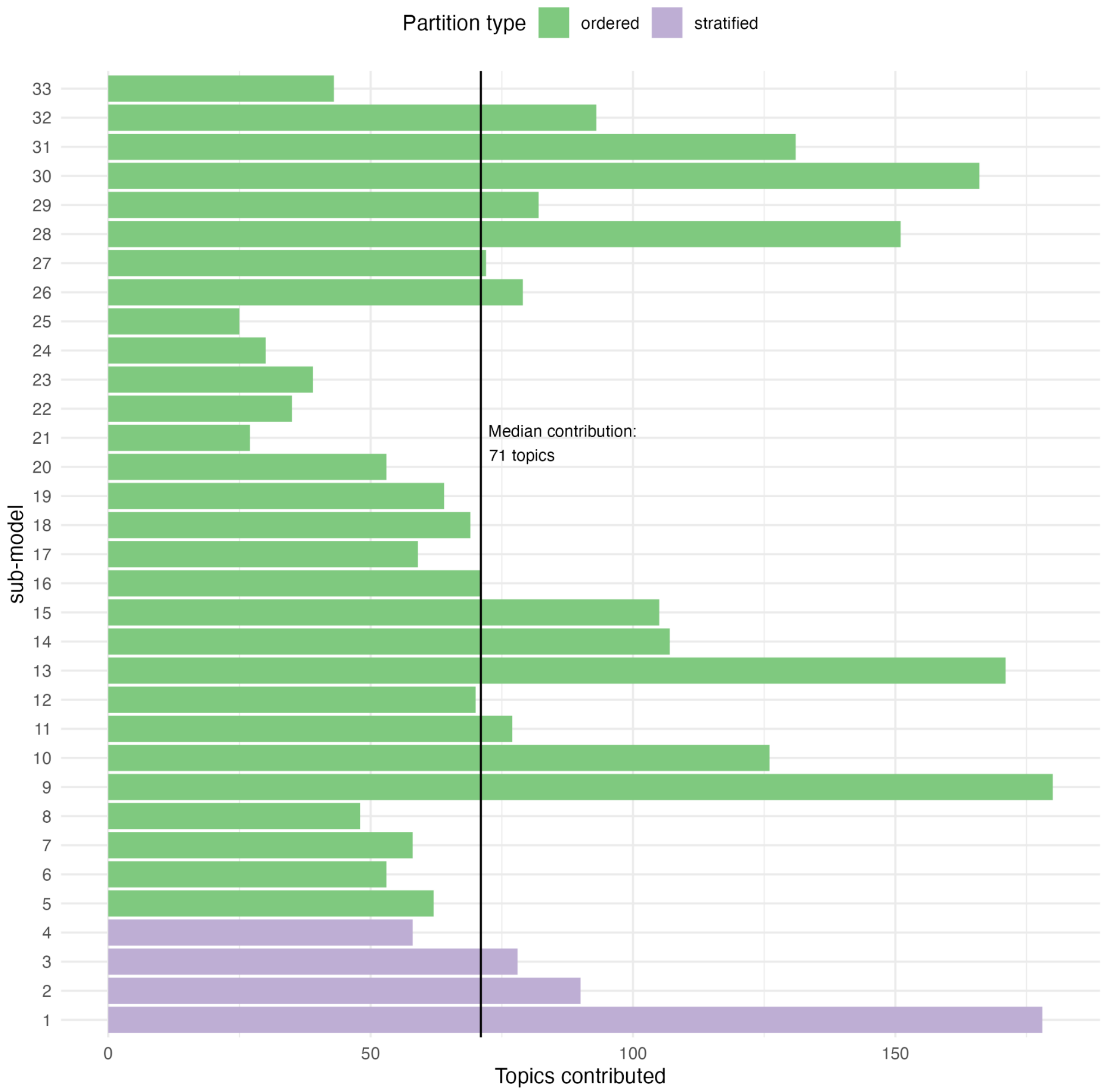

**Fig. S1. Topic model merging.** Number of topics in the final topic model originated in each of the sub-models trained on the corpus partitions.

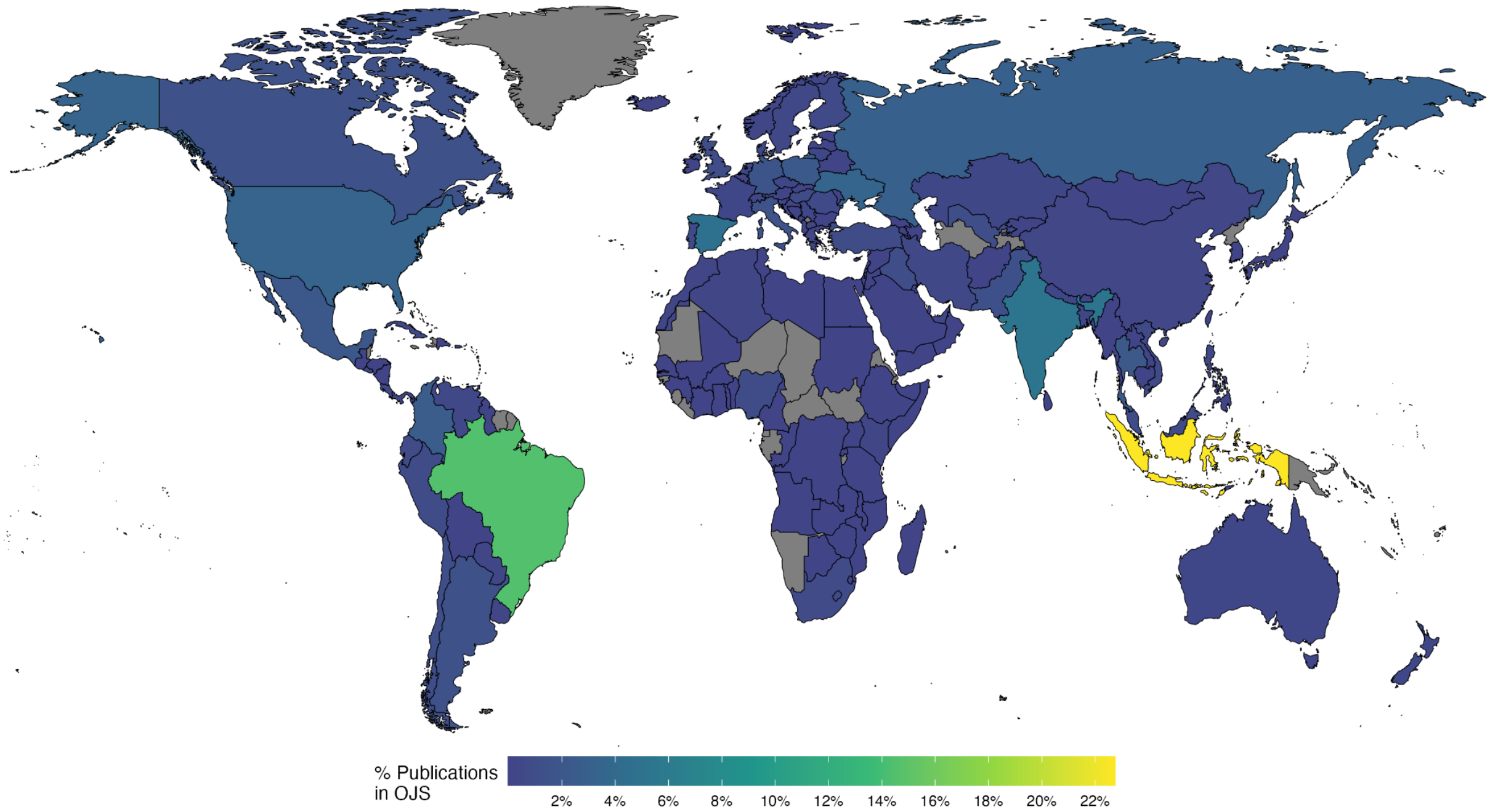

**Figure S2. Geographical distribution of OJS publications (2000-2024).** Publications are assigned to the country where their journal is published.

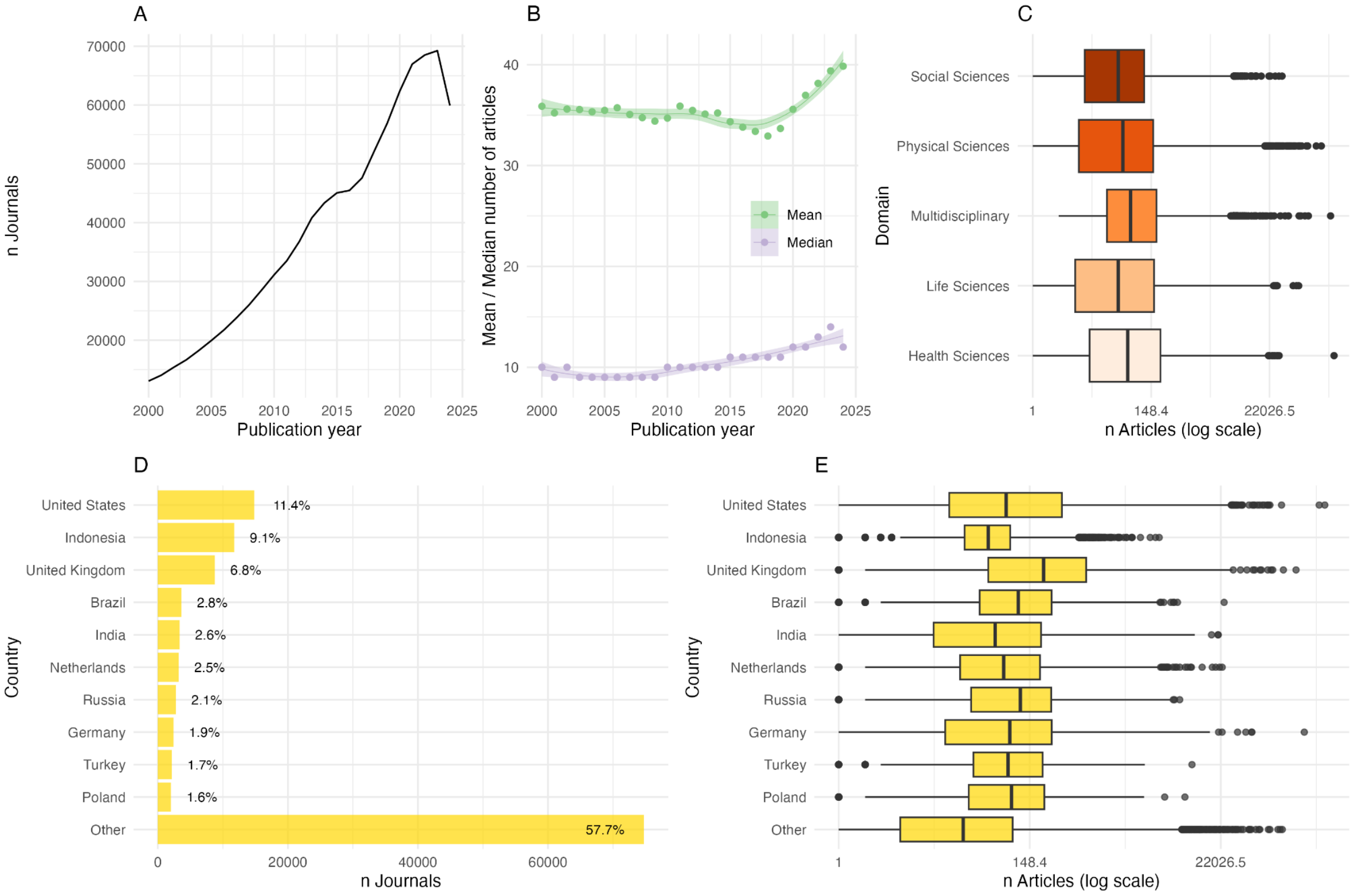

**Figure S3. OpenAlex journals (2000-2024).** (A) Number of OpenAlex journals over time. (B) Mean and median number of publications in OpenAlex journals over time. (C) Distribution of the number of publications in OpenAlex journals, by domain (log scale). Journal domain is assigned using the most frequent domain for articles published in a given journal (if no domain accounts for at least 50% of the publications, the journal is considered Multidisciplinary). (D) Number of OpenAlex journals, by country. (E) Distribution of the number of publications in OpenAlex journals, by country (log scale). **Note**: Journals using OJS are excluded. For figures D and E, the top 10 countries are shown, while all other countries are grouped into the category “Other”.

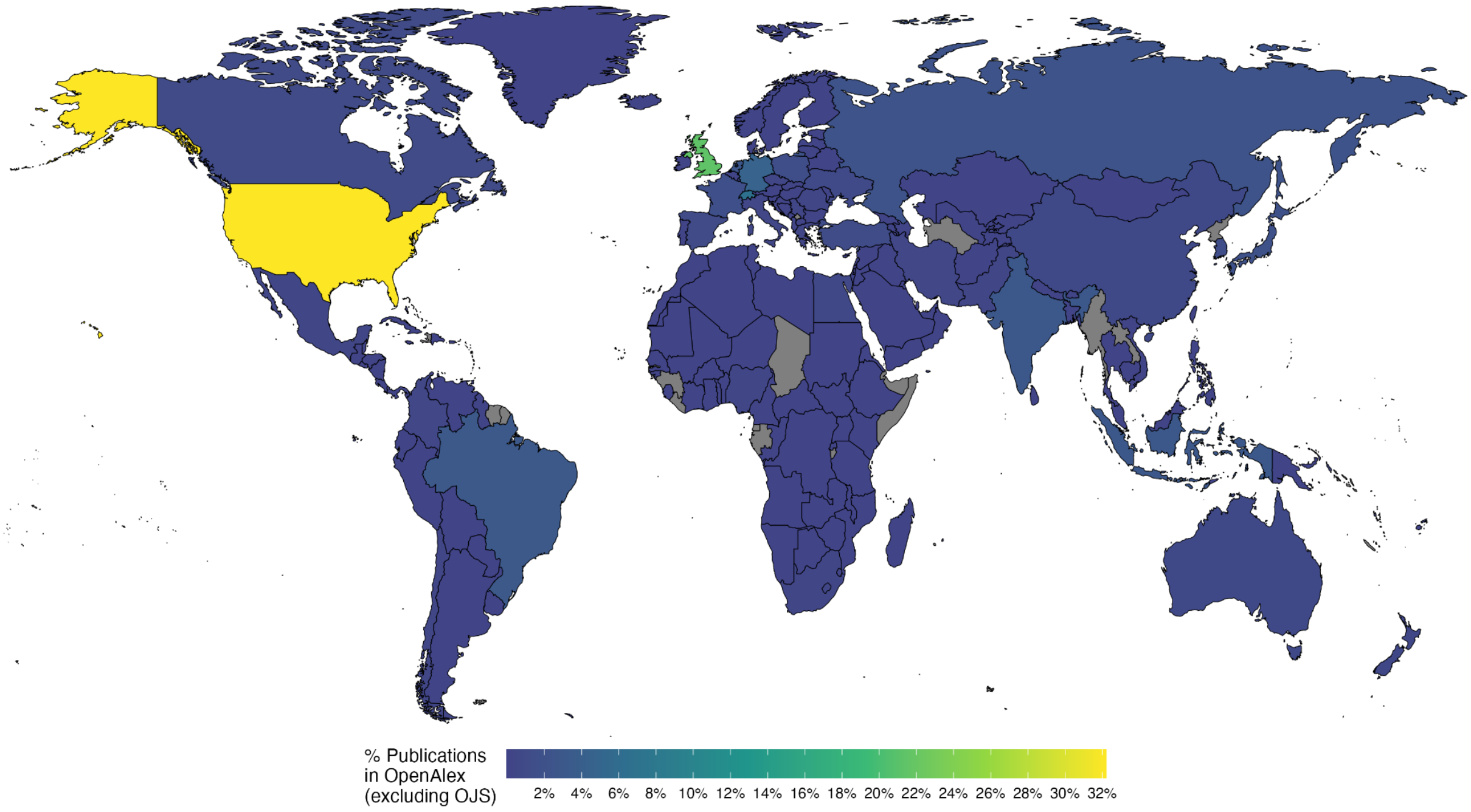

**Figure S4. Geographical distribution of OpenAlex publications (excluding OJS) (2000-2024)**. Publications are assigned to the country where their journal is published.

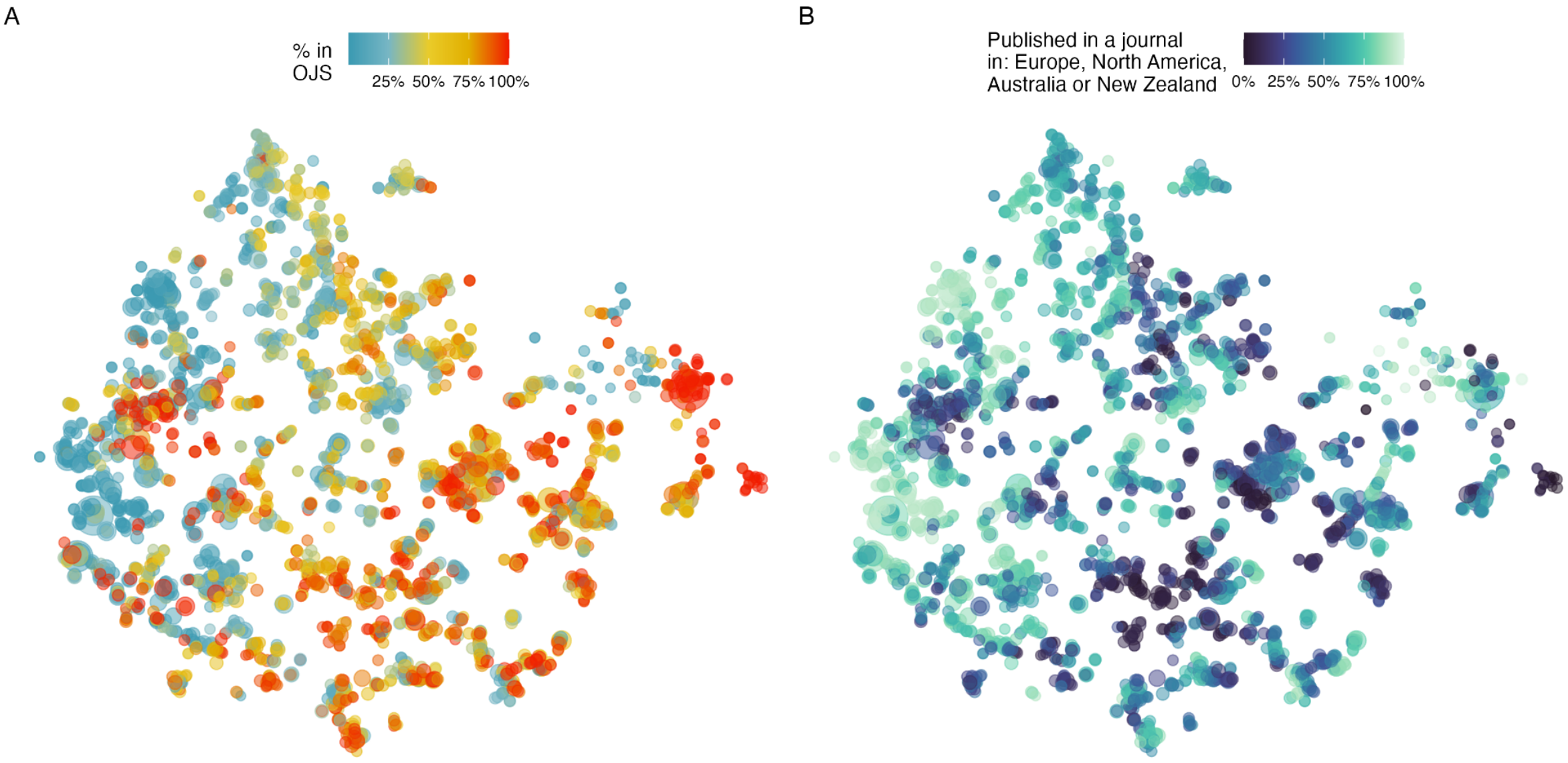

**Figure S5. JUOJS in the topic space**. Two-dimensional representation of the topic space obtained applying PCA and t-SNE algorithms. Size represents each topic’s number of publications. (A) Proportion of publications published in a JUOJS. (B) Proportion of publications published in a journal based in Europe, North America, Australia, or New Zealand for each topic.